\documentclass[
hf,
]{ceurart}

\usepackage{tcolorbox}
\usepackage{booktabs} 
\usepackage{listings}
\usepackage{float}
\usepackage{placeins}
\usepackage{tcolorbox}
\usepackage{ulem}
\usepackage{xcolor}
\usepackage{hyperref}
\usepackage{float}
\usepackage{tikz}
\usepackage{listings}
\usepackage{array}
\usepackage{cleveref}
\usepackage{seqsplit} 
\lstdefinestyle{sparqlgray}{
  language=SPARQL,
  deletecomment=[l]{\#},
  morecomment=[l]{\#},
  commentstyle=\color{gray}\itshape
}
\usetikzlibrary{shapes.geometric, arrows.meta, positioning}
\tikzstyle{decision} = [diamond, draw, fill=blue!10, text width=11em, align=center, inner sep=1pt]
\tikzstyle{process} = [rectangle, draw, fill=green!10, text width=14em, align=center, rounded corners, minimum height=3em]
\tikzstyle{arrow} = [thick,->,>=stealth]

\usepackage{booktabs}   
\usepackage{amsmath}    
\usepackage{caption}    
\usepackage{adjustbox}  

\definecolor{progreen}{RGB}{34, 139, 34}
\definecolor{conred}{RGB}{178, 34, 34}
\definecolor{boxbg}{RGB}{240, 240, 240}

\newtheorem{policy}{Policy}

\lstdefinelanguage{SPARQL}{
    keywords={SELECT,CONSTRUCT,DESCRIBE,ASK,WHERE,FROM,NAMED,PREFIX,BASE,OPTIONAL,FILTER,GRAPH,LIMIT,OFFSET,SERVICE,UNION,EXISTS,NOT,BINDINGS,MINUS},
    keywordstyle=\color{blue}\bfseries,
    ndkeywords={a},
    ndkeywordstyle=\color{purple},
    identifierstyle=\color{black},
    stringstyle=\color{orange},
    commentstyle=\color{gray}\itshape,
    sensitive=true,
    morecomment=[l][\color{green}]{\#},
    moredelim=[is][\color{red}\bfseries]{<<<r}{>>>}, 
    moredelim=[is][\color{violet}\bfseries]{<<<b}{>>>}, 
    moredelim=[is][\color{orange}\bfseries\uline]{<<<u}{>>>},
    moredelim=[is][\color{orange}\bfseries]{<<<o}{>>>} 
}

\lstdefinelanguage{Turtle}{
    keywords={},
    keywordstyle=\color{blue}\bfseries,
    stringstyle=\color{orange},
    commentstyle=\color{gray}\itshape,
    morecomment=[l][\color{gray}]{\#},
    moredelim=[is][\color{red}\bfseries]{<<<r}{>>>}, 
    moredelim=[is][\color{violet}\bfseries]{<<<b}{>>>}, 
    moredelim=[is][\color{orange}\bfseries\uline]{<<<u}{>>>}, 
    moredelim=[is][\color{orange}\bfseries]{<<<o}{>>>} 
}

\lstdefinelanguage{JSON}{
    literate=
     *{0}{{{\color{blue}0}}}{1}
      {1}{{{\color{blue}1}}}{1}
      {2}{{{\color{blue}2}}}{1}
      {3}{{{\color{blue}3}}}{1}
      {4}{{{\color{blue}4}}}{1}
      {5}{{{\color{blue}5}}}{1}
      {6}{{{\color{blue}6}}}{1}
      {7}{{{\color{blue}7}}}{1}
      {8}{{{\color{blue}8}}}{1}
      {9}{{{\color{blue}9}}}{1}
      {:}{{{\color{black}:}}}{1}
      {,}{{{\color{black},}}}{1}
      {"}{{{\color{orange}"}}}{1},
    stringstyle=\color{orange},
    commentstyle=\color{gray},
    keywordstyle=\color{blue}\bfseries,
    moredelim=[is][\color{red}\bfseries]{<<<r}{>>>}, 
    moredelim=[is][\color{violet}\bfseries]{<<<b}{>>>}, 
    moredelim=[is][\color{orange}\bfseries]{<<<o}{>>>}, 
    moredelim=[is][\color{orange}\bfseries\uline]{<<<u}{>>>} 
}
\makeatletter
\@ifundefined{LaTeXML}
  {}                               
  {\lstset{numbers=none}}          
\makeatother

\begin{document}

\copyrightyear{2026}
\copyrightclause{Copyright for this paper by its authors.
  Use permitted under Creative Commons License Attribution 4.0
  International (CC BY 4.0).}

\conference{Fourth International Workshop on Semantic Industrial Information Modelling (SemIIM), co-located with ISWC 2026: 25th International Semantic Web Conference, October 26, 2026, Bari, Italy}
\title{An Improved RDF Representation of the\texorpdfstring{\\}{ }Asset Administration Shell}

\author[1]{Stephan Grimm}[%
orcid=0009-0006-7970-6867,
email=stephan.grimm@siemens.com,
]
\author[2]{Hossein Rimaz}[%
orcid=0000-0002-7777-9556,
email=hossein.rimaz@metaphacts.com,
]

\author[3]{Ken Wenzel}[%
orcid=0000-0002-6047-6153,
email=ken.wenzel@iwu.fraunhofer.de,
]
\author[3]{Maik Schoesau}[%
orcid=0009-0009-8396-9805,
email=maik.schoesau@iwu.fraunhofer.de,
]
\author[4]{Wan Li}[%
orcid=0009-0009-4888-0629,
email=w.li@iat.rwth-aachen.de,
]
\author[5]{Paulo Zanini}[%
orcid=0009-0000-3585-9112,
email=paulo.zanini@gmail.com,
]
\author[6]{Andreas Neumann}[%
orcid=0009-0003-7263-9946,
email=andreas.neumann@freelancecatalyst58.onmicrosoft.com,
]
\author[3]{Sasha Genevieve Coelho}[%
orcid=0009-0003-3273-5116,
email=sasha.genevieve.coelho@iwu.fraunhofer.de,
]
\address[1]{Siemens AG, Otto-Hahn-Ring 6, 81739 Munich}
\address[2]{metaphacts GmbH (part of Digital Science), Wieslocher Str. 38, 69190 Walldorf}
\address[3]{Fraunhofer  IWU, Reichenhainer Str 88, 09126 Chemnitz}
\address[4]{Chair of Information and Automation Systems for Process and Material Technology, RWTH Aachen, Turmstr. 46, 52064 Aachen}
\address[5]{SEW Eurodrive GmbH \& Co KG, Ernst-Blickle Straße 42, 76646 Bruchsal}
\address[6]{Freelance Catalyst}

\begin{abstract}
The Asset Administration Shell (AAS) is a framework for managing industrial Digital Twin (DT) information. Next to serializations in XML and JSON, it also supports a representation based on the Resource Description Framework (RDF). However, the initial specification of how AAS data is expressed and serialized in RDF bears various problems for pragmatic usage and clashes in parts with some fundamental principles of information representation established by the Linked Data and Knowledge Graph communities. In this paper, we identify specific representational issues that hinder the use of AAS content in RDF-based knowledge graphs and propose updates to the AAS-RDF representation to resolve them. We systematically analyze these issues, propose mitigation policies, and demonstrate their impact through experimental results and a real-world case study. By removing these impediments, we aim to increase RDF adoption within the AAS community and enable the use of standard RDF tools for querying and validating AAS-based DTs.
\end{abstract}


\maketitle

\section{Introduction}\label{sec:intro}
The Asset Administration Shell (AAS) has emerged as a leading technology for interoperable Industry~4.0 data models.  
Integrating AAS with Semantic Web technologies based on the Resource Description Framework (RDF) offers significant potential for semantic interoperability of Digital Twins (DTs). 
On the one hand, it enables the immediate application of established RDF-based tools to AAS models, specifically the SPARQL Protocol and RDF Query Language for expressive querying and the Shapes Constraint Language (SHACL) for rigorous data validation. On the other hand, it facilitates the grounding of AAS semantic identifiers in semantically expressive domain ontologies capturing both structural information and domain knowledge within the uniform representation framework of RDF.

Although 
AAS with RDF has been proposed by Bader et al. \cite{bader2019semantic} and implemented, RDF has not gained widespread adoption within the AAS community.
Instead, JSON and XML remain the dominant formats, partly due to developers’ familiarity with these technologies.
The current AAS-RDF serialization presents practical challenges because it lacks structural optimizations associated with Linked Data best practices. This has contributed to limited practical experience, which this paper addresses. Its deficiencies include metamodel verbosity that hinders efficient graph navigation and intuitive querying, identifiers stored as strings rather than linked IRIs, long navigation paths caused by indirect references, and redundant vocabulary for native RDF concepts.



To address these hurdles, we propose a lean and practical solution that avoids changes to the fundamental AAS metamodel. Instead, it defines clear policies and guidelines for more effective and efficient RDF serialization. This paper (i) identifies the key issues limiting the practical usability of AAS-RDF, (ii) proposes lean policies to address them, and (iii) validates the policies through a case study and performance experiments.
\section{Related Work}\label{sec:related}
This section introduces AAS and RDF as the core concepts of this paper and reviews related work addressing the combination of the two.

\subsection{Asset Administration Shell}
The AAS is
a standardized approach for representing digital twins of industrial assets. It provides a structured digital representation of an asset
that is intended to be interoperable across systems and organizational boundaries. A key idea is that proprietary internal implementations of an asset can remain unchanged while standardized external interfaces are used for information exchange \cite{tantik2017integrated}.

The AAS metamodel specifies the core structural elements of this representation. An
\texttt{\seqsplit{AssetAdministrationShell}} is an identifiable entity
that contains metadata about the shell itself, information about the asset via \texttt{assetInformation}, and references to one or more submodels. Within \texttt{assetInformation}, identifiers such as \texttt{globalAssetId} can be used to identify the represented asset globally~\cite{aas_metamodel}.

Submodels are the modular building blocks of the AAS. They partition the digital representation into well-defined aspects such as technical data, nameplate information, or maintenance. Each \texttt{Submodel} is identifiable and contains \texttt{SubmodelElements} representing concrete pieces of information. Relevant element types include data-oriented elements such as \texttt{Property}, \texttt{MultiLanguageProperty},
\texttt{File}, 
and \texttt{ReferenceElement}, as well as interaction-oriented elements such as \texttt{Operation} and \texttt{EventElement}. Complex structures can be formed with \texttt{SubmodelElementCollection} and \texttt{SubmodelElementList}, the latter of which preserves element order.

Semantic identifiers support interoperability by linking AAS elements through \texttt{semanticId} to defined concepts in dictionaries, classifications, or ontologies. This mechanism is essential to connect the structural AAS model to shared domain meaning~\cite{aas_metamodel}.

The AAS specification distinguishes two kinds of references.
A \texttt{ModelReference} refers to an element within the AAS model, potentially across AAS boundaries, by means of an ordered list of keys that identifies the target along a model path. By contrast, an \texttt{ExternalReference} points to an entity outside the AAS model, for example a concept description or external ontology term.

\subsection{Resource Description Framework}
RDF \cite{rdf11} is a W3C standard for representing information as graphs on the Web and in knowledge-based systems. It is a foundational technology of the Semantic Web and is designed to support interoperable, machine-processable data exchange across heterogeneous systems. In RDF, information is expressed as triple statements of the form subject--predicate--object, which together form a graph.

RDF distinguishes Internationalized Resource Identifiers (IRIs), literals, and blank nodes. IRIs provide global identifiers for resources and predicates. Literals represent values in different formats, e.g., strings, numbers, dates, or language-tagged text, while blank nodes denote resources without global IRIs. RDF supports direct links between identifiable resources, typed literals, and multilingual text.


SPARQL is the W3C query language for RDF and provides expressive graph-pattern matching for retrieving and transforming data~\cite{sparql}. SHACL validates RDF graphs against structural and semantic constraints expressed as shapes~\cite{shacl}. Together, RDF, SPARQL and SHACL form a mature stack for representing, querying and validating relational data within Knowledge Graphs, that can also be utilized for AAS data.
\subsection{Prior Work}
Integrating AAS with Semantic Web technologies provides a foundation for advanced interoperability and data validation. Bader et al. \cite{bader2019semantic} proposed RML-based conversion rules that largely shaped the official AAS-RDF representation (available as an OWL ontology and SHACL constraints\footnote{\url{https://github.com/admin-shell-io/aas-specs-metamodel/tree/master/schemas/rdf}}).

Rongen et al. \cite{rongen2023modelling} instead argue for mapping AAS data with semantic identifiers to custom RDF models, making the store a "digital shadow" for complex queries. They consider standard AAS difficult to query because of indirection and deep nesting. The projection supports semantic discovery but creates synchronization challenges between the operational AAS and its shadow and exposes an expressivity mismatch between the AAS metamodel and OWL/SHACL.


In contrast, Rimaz et al. \cite{rimaz2024semantic,rimaz2023good} demonstrate rule-based reasoning and SHACL validation with the official mapping and their open-source conversion tool. A key advantage of the standardized representation is schema stability, enabling reusable, federated SPARQL queries unlike varying property graph or relational schemas. Sahlab et al. \cite{sahlab2025asset} used this capability to compare distinct AAS instances.


While early approaches relied on SPARQL~\cite{bouter2021towards} or SPIN~\cite{huang2022enabling} for reuse and discovery use-cases, recent research by Metovi\'c et al.~\cite{aas-semantic-matching-graph} tackles the information discovery challenges for DTs using a hybrid graph matching approach based on the RDF representation of AAS. By combining rule-based SPARQL pre-filtering with RDF2vec embeddings, they address the challenges of semantic heterogeneity and vocabulary mismatch in AAS-based DT networks.

\section{Issues with the Original AAS-RDF Serialization}\label{sec:issues}
This section identifies limitations in the current AAS-RDF serialization based on experimental and practical usage, proposing design policies to address them. These observations arise from processing AAS-RDF structures with standard tools, focusing on SPARQL-based querying. The identified issues and proposed policies are evaluated against Linked Data and Semantic Web best practices, particularly those concerning efficient navigation and querying of RDF-based knowledge graphs.
We highlight aspects in which the current AAS-RDF serialization does not fully align with these principles and discuss the resulting practical limitations and challenges.

\begin{figure}[!hb]
    \centering
    \includegraphics[width=0.54\linewidth]{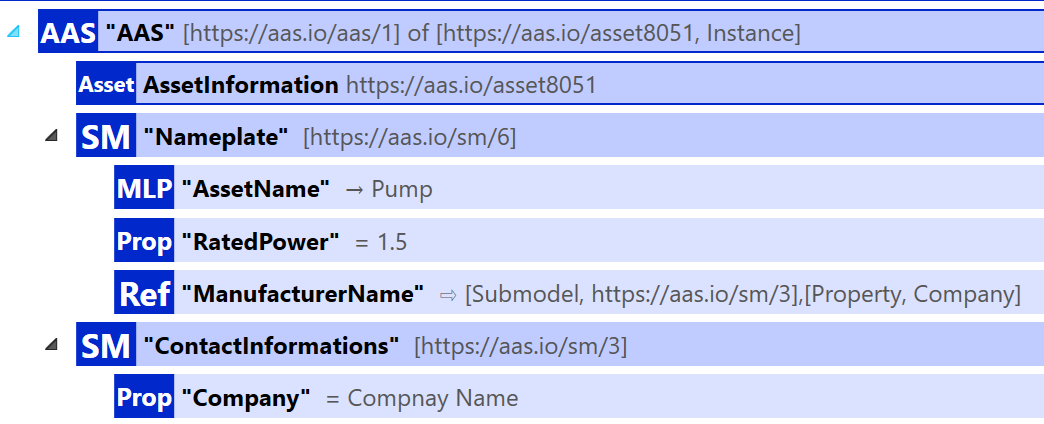}
    \caption{A simple AAS with two submodels and different properties like asset name and rated power.}
    \label{fig:simpleaas}
\end{figure}

To discuss these issues and policies, we introduce a running example of a simple AAS, depicted in \Cref{fig:simpleaas}\footnote{The screenshot is taken from the AASX Package Explorer tool available at \url{https://github.com/eclipse-aaspe/package-explorer}}. It shows a single AAS with submodels for nameplate, with product-related properties, and for contact information with a shared property for company. \Cref{lst:issueExample} shows the corresponding AAS-RDF serialization in Turtle (TTL) syntax, as obtained from prevalent implementations following the AAS Ontology introduced in \cite{bader2019semantic}. 
This example will be used throughout the following subsections to illustrate the identified deficiencies and to motivate the proposed improvements.

\begin{lstlisting}[language=Turtle, caption={Example for the current AAS-RDF serialization in TTL format.}, label={lst:issueExample}, basicstyle=\fontsize{8.5pt}{7.8pt}\ttfamily, escapeinside={(*}{*)}]
 1  @prefix xsd:     <http://www.w3.org/2001/XMLSchema#> .
 2  @prefix aas:     <https://admin-shell.io/aas/3/0/> .
 3  @prefix aas-aas: <https://admin-shell.io/aas/3/0/AssetAdministrationShell/> .
 4  @prefix aas-id:  <https://admin-shell.io/aas/3/0/Identifiable/> .
 5  @prefix aas-ai:  <https://admin-shell.io/aas/3/0/AssetInformation/> .
 6  # more namespaces excluded to save space
 7  ...
 8  @base <https://aas.io/> .
 9
10  <aas/1> a aas:AssetAdministrationShell ;
11    aas-id:id "https://aas.io/aas/1" ;
12    aas-aas:assetInformation [ a aas:AssetInformation ;
13      aas-ai:assetKind aas-assetkind:Instance ;
14      aas-ai:globalAssetId "https://aas.io/asset8051" ] ;
15    aas-aas:submodels
16      [ a aas:Reference ;
17        aas-ref:keys [ a aas:Key ;
18          aas-key:type aas-keyT:Submodel ;
19          aas-key:value "https://aas.io/sm/3" ] ;
20        aas-ref:type aas-refT:ModelReference ],
21      [ a aas:Reference ;
22        aas-ref:keys [ a aas:Key ;
23          aas-key:type aas-keyT:Submodel ;
24          aas-key:value "https://aas.io/sm/6" ] ;
25        aas-ref:type aas-refT:ModelReference ] .
26
27  <sm/3> a aas:Submodel ;
28    aas-referable:idShort "ContactInformation" ;
29    aas-id:id "https://aas.io/sm/3" ;
30    aas-haskind:kind aas-modellingkind:Instance ;
31    aas-submodel:submodelElements
32      [ a aas:Property ;
33        aas-prop:value "Company Name" ;
34        aas-prop:valueType aas-typ:String ;
35        aas-referable:idShort "Company" ] .
36
37  <sm/6> a aas:Submodel ;
38    aas-referable:idShort "Nameplate" ;
39    aas-id:id "https://aas.io/sm/6" ;
40    aas-haskind:kind aas-modellingkind:Instance ;
41    aas-submodel:submodelElements
42      [ a aas:MultiLanguageProperty ;
43        aas-referable:idShort "AssetName" ;
44        aas-mlp:value
45          [ a aas:LangStringTextType ;
46            aas-mls:language "de" ; aas-mls:text "Pumpe" ],
47          [ a aas:LangStringTextType ;
48            aas-mls:language "en" ; aas-mls:text "Pump" ] ],
49      [ a aas:ReferenceElement ;
50        aas-referable:idShort "ManufacturerName" ;
51        aas-ref:value [ a aas:Reference ;
52          aas-ref:type aas-refT:ModelReference ;
53          aas-ref:keys
54            [ a aas:Key ; aas-key:type aas-keyT:Property ;
55              aas-key:value "Company" ],
56            [ a aas:Key ; aas-key:type aas-keyT:Submodel ;
57              aas-key:value "https://aas.io/sm/3" ] ] ],
58      [ a aas:Property ;
59        aas-referable:idShort "RatedPower" ;
60        aas-prop:value "1.5" ;
61        aas-prop:valueType aas-typ:Double ] .
\end{lstlisting}


\smallskip

For each of the issues, we propose a solution regarding what to change in the RDF representation of AAS content to mitigate the identified problems. Overall, our proposed solution will be lean and minimalistic in that it does not require changes to the AAS metamodel or other disruptive measures. We suggest slight adjustments and policies to guide future implementations. Listing~\ref{lst:solutionExample} illustrates our solution for improved serialization after applying the proposed policies and best practices. It is supposedly simpler for querying and allows for better graph navigation.

\newpage

\begin{lstlisting}[language=Turtle, caption={Example for an improved AAS-RDF serialization in TTL format}, label={lst:solutionExample}, basicstyle=\fontsize{8.5pt}{7.8pt}\ttfamily]
 1  @prefix aas:     <https://admin-shell.io/aas/3/> .
 2  @prefix aas-ext: <https://admin-shell.io/aas/3/extended/> .
 3  @prefix xsd:     <http://www.w3.org/2001/XMLSchema#> .
 4  @base <https://aas.io/> .
 5
 6  <aas/1> a aas:AssetAdministrationShell ;
 7    aas:id "https://aas.io/aas/1" ;
 8    aas:assetInformation [ a aas:AssetInformation ;
 9      aas:assetKind aas:AssetKind_Instance ;
10      aas:globalAssetId "https://aas.io/asset8051" ;
11      aas-ext:resource <asset8051> ] ;
12    aas:submodel
13      [ a aas:Reference ;
14        aas-ext:resource <sm/3> ;
15        aas:referenceType aas:ReferenceType_ModelReference ;
16        aas:key ( [ a aas:Key ; aas:keyType aas:KeyType_Submodel ;
17          aas:value "https://aas.io/sm/3" ] ) ],
18      [ a aas:Reference ;
19        aas-ext:resource <sm/6> ;
20        aas:referenceType aas:ReferenceType_ModelReference ;
21        aas:key ( [ a aas:Key ; aas:keyType aas:KeyType_Submodel ;
22          aas:value "https://aas.io/sm/6" ] ) ] .
23
24  <sm/3> a aas:Submodel ; aas:id "https://aas.io/sm/3" ;
25    aas:idShort "ContactInformation" ;
26    aas:modelingKind aas:ModellingKind_Instance ;
27    aas:submodelElement <sm/3/Company> .
28  <sm/3/Company> a aas:Property ; aas:idShort "Company" ;
29    aas:value "Company Name" ; aas:valueType xsd:string .
30
31  <sm/6> a aas:Submodel ; aas:id "https://aas.io/sm/6" ;
32    aas:idShort "Nameplate" ;
33    aas:modelingKind aas:ModellingKind_Instance ;
34    aas:submodelElement
35      [ a aas:MultiLanguageProperty ; aas:idShort "AssetName" ;
36        aas:value "Pumpe"@de, "Pump"@en ],
37      [ a aas:ReferenceElement ; aas:idShort "ManufacturerName" ;
38        aas:value [ a aas:Reference ;
39          aas-ext:resource <sm/3/Company> ;
40          aas:referenceType aas:ReferenceType_ModelReference ;
41          aas:key ( [ a aas:Key ; aas:keyType aas:KeyType_Submodel ;
42              aas:value "https://aas.io/sm/3" ]
43            [ a aas:Key ; aas:keyType aas:KeyType_Property ;
44              aas:value "Company" ] ) ] ],
45      [ a aas:Property ; aas:idShort "RatedPower" ;
46        aas:value "1.5"^^xsd:double ;
47        aas:valueType xsd:double ] .
\end{lstlisting}



\subsection{IRI Representation as Data Literals}
In the current AAS-RDF serialization, identifiers intended to function as IRIs are sometimes represented as string literals. This conflicts with the Linked Data paradigm, where an IRI not only provides globally unique identification but also supports graph traversal when used in the subject or object position of a triple. String identifiers break the otherwise coherent RDF graph because literals cannot occur in subject position, and no further statements can be made about them.

IRIs appear as strings in global asset IDs, semantic IDs that point to IRIs, and references from AASs to submodels. In Listing~\ref{lst:issueExample}, examples include the global asset ID in line 14, submodel identifiers used as reference-key values in lines 17-19 and 22-24, and the referenced submodel identifier repeated as a literal in line 29. The last is redundant with the resource IRI in lines 27-28, while the first two lack corresponding object IRIs in the graph.

This is particularly cumbersome for queries navigating from an identifiable AAS node. Each string IRI must first be extracted through an additional triple pattern and then cast to a resource using \texttt{IRI()}, unnecessarily complicating the query and affecting performance.


%

\smallskip

To align with Linked Data principles, references to entities should always be represented as IRIs rather than literals. At the same time, preserving the AAS metamodel requires retaining these identifiers as string literals within explicit ID data fields.

For this purpose, we formulate the following policy for serializing AAS in RDF.
\begin{policy}[Identifiables as IRIs]\label{pol:identifiable-iris}
AAS Identifiables should always appear as named nodes in form of explicit IRIs\footnote{If their 
ID is already a valid IRI then this is to be used. If 
the ID is not an IRI then either use a generated IRI or use the ID as a relative IRI to the @base within the RDF document.}. 
Whenever an element refers to an Identifiable, the corresponding IRI should be provided as the object of the predicate \texttt{aas-ext:resource}, alongside the identifier encoded as a string literal.
\end{policy}

This policy makes AAS Identifiables directly navigable through IRIs. References to them point to the corresponding RDF IRI through \texttt{aas-ext:resource}, an additional AAS ontology term. Such shortcuts are kept in a separate namespace.


Listing~\ref{lst:solutionExample}, lines 28-29, identifies the \texttt{company} property by an IRI in triple subject position, allowing statements about its content. Lines 10-11 represents the global asset ID both as an \texttt{aas:globalAssetId} string and as an RDF resource. In lines 13-15 and 38-44, \texttt{aas-ext:resource} directly identifies a referenced submodel or property, shortening the key-value path for easier navigation.

\subsection{Structural Inefficiencies in Namespace Design}\label{sec:issue-namespaces}

The current AAS-RDF serialization presents substantial usability problems in the design of its namespace and property IRIs. Property IRIs such as 
\texttt{https://admin-shell.io/\allowbreak
aas/\allowbreak
3/\allowbreak
1/\allowbreak
AssetInformation/\allowbreak
globalAssetId} encode minor version information and scope each property to its surrounding metamodel class. Scoping to classes means that semantically related properties receive distinct IRIs, for example \texttt{.../Key/value} and \texttt{.../ReferenceElement/value}, preventing them from being treated as reusable vocabulary terms. Embedding version numbers means that even a minor revision of the AAS specification changes every IRI in the vocabulary, effectively turning each release into a breaking change that invalidates existing SPARQL queries and SHACL shapes\footnote{\url{https://github.com/admin-shell-io/aas-specs-metamodel/issues/616}\\\url{https://github.com/admin-shell-io/aas-specs-metamodel/issues/615}}. Together, these two design choices force query authors to declare numerous class-specific prefixes, as illustrated in Listing~\ref{lst:issueExample} (lines 3--5), instead of relying on the single concise \verb|aas:| namespace 
used in the revised representation shown in Listing~\ref{lst:solutionExample}.

\smallskip
A revised AAS-RDF ontology should therefore provide a stable core namespace and expose properties as reusable vocabulary terms wherever possible. To this end, we propose the following policy for the design of an improved AAS-RDF ontology.


\begin{policy}[Reduced Namespaces]\label{pol:namespaces}
The AAS ontology shall use a stable namespace (\texttt{aas: <https:/\allowbreak/%
admin-shell.io/\allowbreak
aas/\allowbreak
3/>}). Property IRIs must be "flattened" by removing class-name prefixes. Equivalent properties across classes shall be merged into a single IRI, while semantically distinct collisions shall be resolved through explicit renaming or dedicated sub-namespaces (e.g., \verb|aas-iec61360:|).
\end{policy}

Applying this policy first means removing minor version fragments from the core AAS namespace, yielding a stable vocabulary IRI that remains valid across minor AAS revisions. Second, property IRIs are flattened by removing class-name prefixes where applicable, so that properties become direct members of the \verb|aas:| namespace, for example \verb|aas:creator| instead of \texttt{.../AdministrativeInformation/\allowbreak creator}. This significantly shortens RDF serializations and makes SPARQL queries easier to write and maintain. 

We deliberately retain the major version. Unlike a general-purpose vocabulary, AAS is an evolving structural specification for a data container. For example, version~2 and version~3 \texttt{Submodel}s differ in required properties, composition rules, and validation constraints. The major version makes these differences explicit, keeps SHACL shape graphs self-contained, prevents federated endpoints from mixing structurally incompatible instances, and makes migration deliberate and transparent.

When merging property namespaces, several corner cases require attention. Properties sharing a local name but differing in semantics are disambiguated by renaming (e.g., \texttt{kind} becomes \texttt{modelling\allowbreak Kind} and \verb|aas:qualifierKind|) or by a dedicated namespace for terms from a separate specification scope, such as \verb|aas-iec61360:|. Enumeration instances connect class and member with an underscore (e.g., \texttt{aas:EntityType\_CoManagedEntity}). A special case is \texttt{aas:value}, whose range varies between literals and resources. Retaining one uniform IRI improves usability but conflicts with OWL~2~DL, which forbids a term from being both an \texttt{owl:DatatypeProperty} and an \texttt{owl:ObjectProperty}. We consider treating \texttt{aas:value} as a general \texttt{rdf:Property} acceptable, since the AAS-RDF vocabulary prioritises practical interoperability over description-logic reasoning.

Furthermore, property names use the singular form \texttt{aas:submodelElement} rather than the plural \texttt{aas:submodelElements} for closer alignment with the AAS metamodel. JSON uses plural names for multivalued properties to denote collections, whereas RDF represents each value as an individual predicate-object assertion. The singular form therefore reflects one structural link rather than a container-centric view.

\subsection{Loss of Order for Key-Value Pairs}\label{sec:issue-ordering}

In the AAS metamodel, the order of certain elements is semantically significant, including the sequence of \texttt{Key}s in a reference and the elements in a \texttt{SubmodelElementList} when its \texttt{orderRelevant} attribute is \texttt{true}. While JSON and XML inherently preserve order as syntactic formats, RDF is an unordered graph of triples\footnote{RDF separates serialization (syntax) from its information model (semantics). Since serialization order is purely syntactic, semantically relevant order must therefore be modeled explicitly.}. The current AAS-RDF serialization has no dedicated mechanism for this semantic order. Consequently, syntactic order in a Turtle file is not guaranteed after parsing, processing, storage, or reserialization, causing information loss in round trips to ordered formats such as JSON.

For example, Listing~\ref{lst:issueExample}, lines 53-57, captures two keys of a reference as object values of \texttt{aas-ref:keys}. Because RDF triples are unordered, the representation does not indicate which key occurs first in the path. Consequently, this order is lost after storage and re-serialization.

\smallskip

A robust solution must explicitly represent all order-relevant AAS constructs, support SPARQL operations such as indexed retrieval, length calculation, and traversal, and allow elements to be shared across lists.
We therefore propose consistent use of RDF collections, specifically \texttt{rdf:List}, for ordered collections.

\begin{policy}[Order Preservation by RDF lists]\label{pol:order-rdf-list}
Elements that require the preservation of their ordering (\texttt{Submodel\allowbreak Element\allowbreak List}
and \texttt{Key}s for \texttt{Reference}) should always be represented as an RDF collection using the \texttt{rdf:List} construct.
\end{policy}

This approach explicitly models order through the RDF linked list shown in Listing~\ref{lst:solutionExample}, lines 38-44. Turtle's parenthesis shorthand provides a compact, human-readable representation. Although the internal structure is more complex than relying on implicit order, \texttt{rdf:List} is widely supported by RDF tools, permits elements to be reused across lists, and aligns with established OWL and SKOS practices.

An explicit \texttt{aas:index} property simplifies type checking and queries but compromises the sharing of elements across lists, a core Linked Data principle. An RDF container such as \texttt{rdf:Seq} supports sharing and simplifies some queries, but can complicate indexed access and requires additional type validation. The widespread use of \texttt{rdf:List} and robust library support make it the most balanced option.

\subsection{Navigability of Reference Objects}\label{sec:issue-references}

The AAS meta-model and RDF differ fundamentally in how they identify and reference elements. AAS references are ordered key sequences defining a  path that requires algorithmic traversal to be resolved. AAS elements may have global identifiers, parent-relative \texttt{idShort} values, or no identifier.

RDF instead uses IRIs for identifiable resources and blank nodes for anonymous ones, enabling direct access without procedural resolution. A literal translation of AAS references preserves the key sequence but produces verbose structures that are difficult to query and inefficient to traverse. Navigation follows a chain of triples rather than a single source--target edge. Although preserving ordered keys is essential for AAS meta-model compliance, an additional mechanism is needed for direct RDF navigation without sacrificing structural fidelity.

Examples of verbose referencing structures in the current AAS-RDF representation can be seen in the references in Listing~\ref{lst:issueExample}, line 4 or lines 53-57, which require clumsy navigation along key paths when resolved in SPARQL query triple patterns.

\smallskip

We therefore propose augmenting the canonical representation with the shortcut property \texttt{aas-ext:\allowbreak resource}, which links a reference object directly to its resolved RDF target. Typical navigation then uses one triple instead of traversing the full key sequence.


\begin{policy}[Direct Reference Shortcuts]\label{pol:direct-reference}
To reconcile path-based AAS references within RDF graphs:
\begin{enumerate}
\item References should include the property \texttt{aas-ext:resource} linking to the resolved RDF resource.
\item The ordered AAS key sequence must be preserved using an \texttt{rdf:List} to maintain meta-model compliance (according to Policy~\ref{pol:order-rdf-list} from Section~\ref{sec:issue-ordering}).
\end{enumerate}
\end{policy}


As an example from Listing~\ref{lst:solutionExample}, lines 38-44, a multi-key \texttt{Reference} points directly to a target submodel element IRI via the predicate
\texttt{aas-ext:resource}\footnote{In the example from Listing~\ref{lst:solutionExample}, the target IRI \texttt{<sm/3/Company>} for the \texttt{aas-ext:resource} predicate is formed from the values in the key path. In principle, these IRI could be formed according to any function and a standardized IRI generation approach could be worked out as a future contribution.} for efficient graph traversal, while the key sequence remains available for reconstruction and validation.
To preserve complete fidelity with the meta-model, the key sequence is encoded as an \texttt{rdf:List}, ensuring that both ordering and structure remain explicit, as discussed in Section~\ref{sec:issue-ordering}. 
The final key in this sequence holds the local string identifier (e.g., \texttt{idShort}) of the target element, whereas the enclosing \texttt{Reference} instance uses the \texttt{aas-ext:resource} predicate to point directly to the corresponding resolved RDF resource IRI.

This dual representation combines the strengths of both models: it supports efficient graph navigation through direct links while retaining a complete and compliant encoding of AAS reference semantics. As a result, the approach eliminates unnecessary verbosity without loss of information or expressiveness. 

While meta-model compliance is a priority (must), we consider the additional \texttt{aas-ext:resource} predicate as a strongly recommended option (should) that adds a shortcut for efficient graph navigation.
\subsection{Redundant Vocabulary for Datatypes and Multi-Language Properties}
The current RDF serialization of AAS introduces custom vocabulary and structures that duplicate functionalities already well-established in RDF, leading to unnecessary complexity and reduced queryability. This redundancy is particularly evident in the handling of datatypes and multi-language properties.

For XML Schema Definition (XSD) Datatypes, AAS defines custom entities like \texttt{aas:Double}, which redundantly mirrors the functionality of native RDF typed literals (e.g. \texttt{"1.5"}\texttt{\^{}\^{}xsd:double}) using XSD. An example can be seen in Listing~\ref{lst:issueExample} lines 60-61, where not only an AAS-specific data type predicate is used over predefined XSD vocabulary, but also a numeric value is actually encoded as a string, requiring explicit type casting for numeric comparisons in SPARQL queries.

Similarly, for multi-language properties, AAS introduces new predicates such as \texttt{aas:\allowbreak Lang\allowbreak String\allowbreak Text\allowbreak Type}. This duplicates the functionality of native RDF language-tagged strings (e.g., \texttt{"Pump"@en}), which leverage the standard \texttt{rdf:\allowbreak langString} datatype and conform to the BCP47 standard. Hence, standard SPARQL functions such as LANGMATCHES and LANG cannot be utilized. An example can be seen in Listing~\ref{lst:issueExample} lines 44-48.

This duplication of existing RDF capabilities increases the triple count, complicates data retrieval, degrades query performance, and deviates from RDF best practices and the Linked Data principles by introducing non-standard mechanisms where robust, native solutions already exist.

\smallskip

To enhance compliance with RDF best practices and improve queryability, we propose the consistent adoption of established RDF mechanisms for datatypes and multi-language properties based on RDF's native XSD data types and language-tagged string literals according to the following policy.

\begin{policy}[Native RDF Vocabulary]\label{pol:native-rdf-vocab}
For the representation of data types and multi-language string properties, established native RDF mechanisms should consequently be utilized instead of the additionally established AAS metamodel constructs. Specifically, literals should be typed with suitable XSD data types, and multi-language strings should be expressed using the mechanism around \texttt{rdf:LangString} with built-in language tags.
\end{policy}

This policy aims to eliminate redundancy, ensure coherence, and simplify SPARQL queries by allowing direct numerical comparisons without explicit type casting. Listing~\ref{lst:solutionExample} shows examples of the usage of native RDF vocabulary for data literals. In lines 45-47, a properly typed double literal is used together with the respective XSD data type. In lines 35-36, two string literals with name tags are directly assigned as values to a multi-language property to provide labels for the pump in two different languages. 

This proposed solution, while representing a deviation from a strict 1:1 mapping of the AAS meta-model, offers significant advantages by improving queryability, reducing complexity, enhancing performance, and better aligning the AAS-RDF serialization with RDF best practices.
\section{Practical Implications and Challenges}\label{sec:usage}
This section addresses the practical challenges arising from the current AAS-RDF serialization. It  presents experimental results derived from test data and reports on usage experiences from a case study conducted at SEW Eurodrive, a German manufacturing company specialized in drive technology and industrial automation.

\subsection{Insights from Implementation Experiments}\label{sec:experiments}
\label{sec:benchmark}
First, we report on experimental results on measuring the effect of our proposed policies in quantitative terms. We describe a comparison between the proposed RDF representation ("new") that results from applying our policies and the original representation ("old") for a generated test data set.


As part of the contributions of this work, we present a working open-source implementation of our proposed policies within the \texttt{py-aas-rdf} Python library\footnote{\url{https://github.com/mhrimaz/py-aas-rdf}}. The library covers all elements of the AAS metamodel and enables bidirectional conversion between JSON/XML formats and RDF graphs. By supporting both the original serialization and the newly proposed representation, it provides a reference implementation to facilitate data transformation and comparative evaluations.


\subsubsection{Benchmark Design}
\label{subsec:benchmark-design}
Our benchmark evaluates the RDF representations of AAS in terms of both usability for the formulation of queries and runtime performance of queries in triple stores. For usability, we focus on the structural complexity of triple patterns in typical queries on AAS content -- high structural complexity makes it more difficult for developers, or even AI agents, to formulate and maintain queries correctly. For performance, we measure the resulting query latency across different triple store implementations. Python scripts and datasets are available in the project's repository together with full listings of the queries used for evaluation, as further described below\footnote{\url{https://github.com/ma54ik/aas-rdf-benchmarks}}.

To obtain test data, a synthetic yet realistic AAS dataset, comprising over 20,000 AASs with their submodels, was first extracted in JSON format from a test project database about DTs in production lines. The dataset consists of production-line AASs that reference component AASs, such as drive units and sensors, via relationship elements, while each component AAS contains submodels with nested submodel element collections and technical properties such as \texttt{ratedPower}. This was then used to generate two distinct RDF graphs: an ``old representation'' (baseline) and a ``new representation''. The \texttt{py-aas-rdf} python library , which implements our solution from Section~\ref{sec:issues}, was used to convert JSON to RDF, supporting both scenarios.
Since both graphs originate from the same input data, any variations in query behavior are attributable solely to differences in representation.

For query performance, we evaluate both representations on three widely used triple store systems with
different architectures: \textbf{RDF4J} (memory store), \textbf{Virtuoso}
(row-store with SPARQL support), and \textbf{QLever} (indexing scheme optimized
for SPARQL workloads). Following standard default configurations, we loaded each dataset separately and performed a triple-count verification to confirm successful ingestion before executing the benchmark queries.

\smallskip
Three SPARQL queries are used to benchmark key AAS patterns: simple property retrieval, filtering based on asset metadata and technical characteristics, and aggregated analytics over production lines.

\begin{itemize}\vspace{-2mm}
\item Q1 (\textit{Property retrieval for a given AAS}):
retrieves all properties of a given AAS instance. The new
representation navigates directly from the AAS to its submodels and submodel elements,
whereas the old representation explicitly dereferences submodels and navigates through key lists, resolving additional links. The full queries are given in Appendix ~\ref{app:q1}.

\item Q2 (\textit{Filtered selection by asset metadata and rated power}): selects AAS instances based on a specific asset identifier and a technical property (\texttt{ratedPower} above a given threshold). 
The new representation uses direct links,
while the old representation requires navigation through \texttt{AssetInformation}, \texttt{SpecificAssetId}, and key-based submodel references. The full queries are given in Appendix ~\ref{app:q2}.

\item Q3 (\textit{Aggregated analytics over production lines}): counts distinct drive units and computes their average rated power for each production line AAS.
The new representation leverages extended vocabulary and direct value paths,
whereas the old representation requires elaborate navigation through submodels, submodel element collections, relationships, and multiple levels of references. The full queries are given in Appendix ~\ref{app:q3}. 
\end{itemize}

\vspace{-2mm}
Overall, Q1 and Q2 represent typical lookup and filtering operations, whereas Q3
requires more complex graph traversals and aggregations.

\subsubsection{Benchmark Results}
\label{subsec:benchmark-results}

We tested both representations across the three triple stores using the following metrics:\vspace{-2mm}
\begin{description}
  \item[Triple Pattern Complexity.] The number of triple patterns linked through shared variables, derived from the query structure and, where available, the
    execution plans reported by the stores.\vspace{-2mm}
  \item[Latency.] Query execution time reported by the store. We performed an
    initial warm-up run and report the mean over subsequent runs.\vspace{-2mm}
  \item[Triple Count.] Total number of RDF triples per dataset after loading,
    reflecting the compactness of each representation.\vspace{-2mm}
\end{description}

All measurements are carried out on an otherwise idle system with background
maintenance tasks minimized to avoid interference with latency measurements. The benchmark script was executed on a Bash shell under WSL on an HP Firefly 14 inch G10 Mobile Workstation PC with 16\,GB RAM, while the triple stores are hosted on a Linux Debian (Kernel 6.12.57-1) virtual machine.


\smallskip

Table~\ref{tab:benchmark-results} summarizes the performance benchmark results for all combinations of query, representation, and triple store. The old dataset
comprises 2\,003\,324 triples, while the new dataset contains 2\,374\,037 triples. This is an extra percentage of 18.5\% on top of the amount of triples in the old representation, and originates from our strategy of leaving literals in the data redundantly for compliance with the AAS metamodel, as described in Section~\ref{sec:issues}. We consider this acceptable since a moderate increase in triple count of this magnitude does not typically affect system performance.


The counts of linked triple patterns are 11/7 (Q1), 11/8 (Q2), and 20/10 (Q3) for the old/new representation, respectively. This amounts to savings of 36.4\% (Q1), 27.3\% (Q2) and 50.0\% (Q3) for the new over the old representation.

\begin{table*}[htbp] 
  \centering
  \small
  \caption{Mean query latency $l$ in ms for old vs.\ new AAS RDF representation, and percentage savings.}
  \label{tab:benchmark-results}
      \begin{tabular}{l c c c c c c} 
        \toprule
        \textbf{Query} & \multicolumn{2}{c}{\textbf{RDF4J}} & \multicolumn{2}{c}{\textbf{Virtuoso}} & \multicolumn{2}{c}{\textbf{QLever}} \\
        \cmidrule(lr){2-3} \cmidrule(lr){4-5} \cmidrule(lr){6-7}
        & $l$ (old / \textbf{new}) & sav. \% & $l$ (old / \textbf{new}) & sav. \% & $l$ (old / \textbf{new}) & sav. \% \\
        \midrule
        Q1 & 30.71 / \textbf{28.41} &  7.5 & 30.21 / \textbf{29.23} &  3.2 &  87.74 / \textbf{51.79} & 41.0 \\
        Q2 & 92.82 / \textbf{86.58} &  6.7 & 74.49 / \textbf{64.88} & 12.9 & 133.77 / \textbf{75.46} & 43.6 \\
        Q3 & 250.88 / \textbf{154.84} & 38.3 & 126.36 / \textbf{87.40} & 30.8 & 5532.55 / \textbf{91.10} & 98.4 \\
        \bottomrule
      \end{tabular}
\end{table*}

As shown in Table~\ref{tab:benchmark-results}, the new RDF representation consistently reduces query latency despite increasing the triple count from 2.0M to 2.37M. The observed improvements strongly correlate with reduced triple-pattern complexity.
Q3, which achieves the largest reduction in triple patterns (50\%), yields the most substantial speedups across all stores, with QLever showing the largest improvement. However, QLever's gains appear to be partly attributable to query-optimization behavior. By manually altering the evaluation order using subqueries, we were able to significantly reduce Q3 latency in QLever. Nevertheless, these results indicate that minimizing structural indirection can outweigh the cost of a moderate increase in dataset size.

\subsection{Challenges Encountered in a Practical Case Study at SEW}\label{sec:sew-case-study}

SEW Eurodrive provides remote monitoring, predictive analytics, and  management services for production assets to thousands of customers, aggregating data on millions of operational drive trains worldwide. The software supporting those services implements a continuous process of data integration which leverages an Enterprise Knowledge Graph as a semantic layer and as an engine for knowledge-driven schema mappings and transformations, harmonizing data silos in a common information model. Having adopted the AAS as the target metamodel, its original RDF serialization was used at first. 

Once scaling to a few million assets and hundreds of parallel client connections, some of the shortcomings described in this paper were revealed to greatly impact performance or even block feature development, as some queries could not be completed and timed out. To resolve this, SEW extended the RDF schema following specific optimization policies. The benefits were evaluated using a Stardog triplestore containing 1.1 million assets (703 million triples). In the test use case, a user selects a workstation in the front-end, prompting the back-end to resolve its IRI and retrieve the IRIs and Product Designations of all assigned assets.

\begin{table}[h]
\centering
\begin{tabular}{p{4.5cm} p{3.5cm} p{3.5cm}}
\hline
Criterion & Original serialization & SEW Extensions \\
\hline
Number of triple patterns & 15 &6 \\
Path Length (Max/Mean) & 4/2.33 & 1/1 \\
Query execution time & 266 ms & 41 ms\\
\hline
\end{tabular}
\caption{Comparison of SPARQL Queries for SEW Case Study}
\label{tab:case_results}
\end{table}

The original serialization stores the references to the Asset ID, the Semantic ID of submodels and submodel elements, and to the participants of Relationship Elements as Strings underneath generic referencing structures defined by the Referable and Identifiable interfaces. The SPARQL query finds the Asset Administration Shell of the given workstation, then finds the submodel \textit{Hierarchical Structures}, navigates to the \textit{Entry Node} and retrieves the IRIs of all child assets. Then, it matches those assets with their respective Asset Administration Shells, navigates through the \textit{Nameplate Submodel} and retrieves the value of the Product Designation submodel element, specified by its ECLASS identifier. 

%
\newpage
\vspace{2mm}
\begin{lstlisting}[style=sparqlgray, basicstyle=\fontsize{8.5pt}{7.8pt}\ttfamily, caption={Query based on the original AAS Serialization},label={lst:sparql_original_serialization}]
 1  # Same prefixes as in listing 1
 2  SELECT ?asset ?designation where{
 3    ?workstation_shell aas-ai: / aas-ai:globalAssetId /
 4        aas-ref:keys / aas-key:value
 5        "https://sew-eurodrive.de/ekg/asset/station/40400000000009855774";
 6      aas:submodels ?submodel.
 7    ?submodel aas-sid:semanticId / identifiable:identification /
 8        aas-id:id "https://admin-shell.io/idta/HierarchicalStructures/1/0/Submodel";
 9      aas-sm:submodelElements ?entrynode .
10    ?entrynode aas-sid:semanticId / aas-id:id
11        "https://admin-shell.io/idta/HierarchicalStructures/EntryNode/1/0".
12    ?relationship a aas-rel:;
13      aas-rel:first / aas-ref:keys / aas-key:value ?entrynode_iri;
14      aas-sid:semanticId / identifiable:identification / aas-id:id
15        "https://admin-shell.io/idta/HierarchicalStructures/HasPart/1/0";
16      aas-rel:second / aas-ref:keys / aas-key:value ?asset_iri.
17    ?asset_shell aas-ai: / aas-ai:globalAssetId / aas-ref:keys /
18        aas-key:value ?asset_iri;
19      aas:submodels ?nameplate.
20    ?nameplate aas-sid:semanticId / identifiable:identification /
21        aas-id:id "https://admin-shell.io/zvei/nameplate/2/0/Nameplate";
22      aas:submodelElements ?designation_element.
23    ?designation_element aas-sid:semanticId /
24        identifiable:identification / aas-id:id "0173-1#02-AAW338#001";
25      aas-prop:value ?designation. }
\end{lstlisting}

\vspace{4mm}The resulting query is long, complex, and computationally expensive (see Listing~\ref{lst:sparql_original_serialization} and Table ~\ref{tab:case_results}). In practice, queries containing several tens of patterns, issued against billion-triple production databases, require more memory than any feasible virtual machine, so they spill to disk and time out. 

SEW Eurodrive extended the AAS serialization, turning all references into valid IRIs interpreted as nodes in the graph, as proposed in policies \ref{pol:identifiable-iris} and \ref{pol:direct-reference}.  Additionally, dedicated predicates were defined for common relationships, such as the relation between assets and their shells, between a submodel element and its semantic reference, and between parent and child in hierarchical structures. All Submodel Elements were linked as a plain list to the AAS, removing the need to navigate through submodels in case the semantic reference of the property is known a priori. This optimized query finds the shell of a given Workstation matching a single triple, then finds its children following one predicate and fetches the value of a specific property by matching a path to a resource identifying its semantic reference. 

These strategies combined provided a considerably shorter, more understandable, more efficient, and more maintainable query (see Listing~\ref{lst:sparql_sew_serialization} and Table~\ref{tab:case_results}). Without these extensions, SEW would have abandoned Knowledge Graph technology as the unifying back end service for its product-centric software portfolio. 

\vspace{2mm}

\begin{lstlisting}[style=sparqlgray, basicstyle=\fontsize{8.5pt}{7.8pt}\ttfamily,caption={Query based on the AAS serialization extended by SEW Eurodrive},label={lst:sparql_sew_serialization}]
 1  PREFIX sew_aas: <https://sew-eurodrive.de/ekg/schema/aas/AssetAdministrationShell>
 2  # As specified by SEW Eurodrive in their Asset Management Database based on an
 3  # Enterprise Knowledge Graph.
 4  PREFIX sew_se: <https://sew-eurodrive.de/ekg/schema/aas/HasSubmodelElements>
 5  PREFIX sew_aas-sid: <https://sew-eurodrive.de/ekg/schema/aas/HasSemantics>
 6  PREFIX sew_aas-prop: <https://sew-eurodrive.de/ekg/schema/aas/Property>
 7  SELECT  ?asset ?designation where{
 8    ?workstation_shell sew_aas:asset
 9        <https://sew-eurodrive.de/ekg/asset/station/40400000000009855774>;
10      sew_aas:contains ?asset_shell.
11    ?asset_shell sew_aas:asset ?asset;
12      sew_se:Property ?designation_property.
13    ?designation_property sew_aas-sid:semantics
14        <https://sew-eurodrive.de/ekg/ref/0173-1%2302-AAW338%23001>;
15      sew_aas-prop:value ?designation. }
\end{lstlisting}

\section{Conclusion}\label{sec:conclusion}






In this paper, we have identified various crucial issues hindering the practical application of the AAS-RDF representation. As a lean solution, we have proposed a set of explicit policies to follow for the representation of AAS in RDF and the design of the underlying AAS metamodel ontology, which avoids major disruptions, such as changes to the AAS metamodel. Through implementation experiments and a usage case study, we have demonstrated the criticality of these issues in practical application and showcased the benefits of our proposed solution, backed with experimental results. 
With these contributions, we have laid a robust foundation for an enhanced and more efficient representation and serialization of AAS in RDF, providing a clear path forward for implementations within the broader AAS ecosystem. This work actively promotes the wider usage of RDF and its powerful tooling for AAS, and it contributes to the adoption of Semantic Technology within the area of industrial digital twins. 


\subsection*{Declaration on the Use of Generative AI}\label{sec:declaration}\vspace{-2
mm}

For preparing this work, Generative AI (Gemini) was used as a tool for drafting, paraphrasing and rewording textual content. The authors assume full responsibility for all content after thorough review.

\bibliography{aas-rdf-literature}

\appendix
\section{SPARQL Benchmark Queries}
\label{app:sparql-queries}

This appendix lists all SPARQL queries used in the benchmark evaluation (Section ~\ref{subsec:benchmark-design}).
For each query, both the new (proposed) and old (baseline) representations of AAS in RDF are provided.

\subsection{Q1: Property Retrieval for a Given AAS}

\label{app:q1}

\begin{lstlisting}[language=SPARQL, basicstyle=\fontsize{6.4pt}{5.9pt}\ttfamily,caption={[Q1 — New representation]Q1 — New representation\\ \small Q1 performs an identifier-anchored lookup that starts from one explicitly addressed AAS and generically traverses its submodels and nested elements without any semantic or value-based restriction. It thus tests the structural navigability of a Digital Twin.},
  label={lst:app-q1-new}]
PREFIX aas: <https://admin-shell.io/aas/3/>

SELECT ?propertyName ?propertyValue ?valueType
WHERE {
  <$TARGET_URI> a aas:AssetAdministrationShell ;
       aas:submodel/aas:submodelElement/(!<:>*) ?prop .

  ?prop a aas:Property ;
        aas:idShort ?propertyName ;
        aas:value ?propertyValue .

  OPTIONAL { ?prop aas:valueType ?valueType }
}
\end{lstlisting}

\medskip

\begin{lstlisting}[language=SPARQL, basicstyle=\fontsize{6.4pt}{5.9pt}\ttfamily,caption={[Q1 — Old representation]Q1 — Old representation \\ \small Q1 for the old representation must dereference submodel references explicitly by reading the identifier string from the reference's key list and joining it with the id literal of the target submodel, which adds a string-based indirection to every AAS-to-submodel step.},label={lst:app-q1-old}]
PREFIX aas:      <https://admin-shell.io/aas/3/0/>
PREFIX aas-aas:  <https://admin-shell.io/aas/3/0/AssetAdministrationShell/>
PREFIX aas-id:   <https://admin-shell.io/aas/3/0/Identifiable/>
PREFIX aas-ref:  <https://admin-shell.io/aas/3/0/Reference/>
PREFIX aas-key:  <https://admin-shell.io/aas/3/0/Key/>
PREFIX aas-sm:   <https://admin-shell.io/aas/3/0/Submodel/>
PREFIX aas-refb: <https://admin-shell.io/aas/3/0/Referable/>
PREFIX aas-prop: <https://admin-shell.io/aas/3/0/Property/>

SELECT ?propertyName ?propertyValue ?valueType
WHERE {
  ?aas a aas:AssetAdministrationShell ;
       aas-id:id "$TARGET_URI" .

  ?aas aas-aas:submodels / aas-ref:keys / aas-key:value ?smId .

  ?sm aas-id:id ?smId .
  ?sm aas-sm:submodelElements / (!<:>)* ?prop .

  ?prop a aas:Property ;
        aas-refb:idShort ?propertyName ;
        aas-prop:value ?propertyValue .

  OPTIONAL { ?prop aas-prop:valueType ?valueType }
}
\end{lstlisting}

\bigskip
\subsection{Q2: Filtered Selection by Asset Metadata and Rated Power}
\label{app:q2}
\begin{lstlisting}[language=SPARQL, basicstyle=\fontsize{6.4pt}{5.9pt}\ttfamily,caption={[Q2 — New representation]Q2 — New representation\\ \small Q2 for the new representation selects AAS instances by combining a constraint on an asset identifier with a value condition on a technical property.},label={lst:app-q2-new}]
PREFIX aas: <https://admin-shell.io/aas/3/>

SELECT (COUNT(*) as ?c) { 
  ?aas a aas:AssetAdministrationShell ;
    aas:assetInformation/aas:specificAssetId [ aas:value "DriveUnit" ] ;
    aas:submodel/aas:submodelElement/(!<:>) ?p1 .
    ?p1 aas:idShort "ratedPower" ; aas:value ?v1 . 
    FILTER (?v1 > 15.0)
}
\end{lstlisting}

\medskip

\begin{lstlisting}[language=SPARQL, basicstyle=\fontsize{6.4pt}{5.9pt}\ttfamily,caption={[Q2 — Old representation]Q2 — Old representation \\ \small Q2 for the old representation expresses the same selection but must resolve submodel references through their key lists and join the extracted identifier string with the id literal of the submodel. Because property values are stored as plain strings, the numeric comparison also requires an explicit cast to \texttt{xsd:double}.},label={lst:app-q2-old}]
PREFIX aas:      <https://admin-shell.io/aas/3/0/>
PREFIX aas-aas:  <https://admin-shell.io/aas/3/0/AssetAdministrationShell/>
PREFIX aas-ai:   <https://admin-shell.io/aas/3/0/AssetInformation/>
PREFIX aas-said: <https://admin-shell.io/aas/3/0/SpecificAssetId/>
PREFIX aas-ref:  <https://admin-shell.io/aas/3/0/Reference/>
PREFIX aas-key:  <https://admin-shell.io/aas/3/0/Key/>
PREFIX aas-id:   <https://admin-shell.io/aas/3/0/Identifiable/>
PREFIX aas-sm:   <https://admin-shell.io/aas/3/0/Submodel/>
PREFIX aas-refb: <https://admin-shell.io/aas/3/0/Referable/>
PREFIX aas-prop: <https://admin-shell.io/aas/3/0/Property/>
PREFIX xsd:      <http://www.w3.org/2001/XMLSchema#>

SELECT (COUNT(*) AS ?c)
WHERE {
  ?aas a aas:AssetAdministrationShell ;
       aas-aas:assetInformation / aas-ai:specificAssetIds [
         aas-said:value "DriveUnit"
       ] ;
       aas-aas:submodels / aas-ref:keys / aas-key:value ?smId .

  ?sm aas-id:id ?smId ;
      aas-sm:submodelElements / (!<:>) ?p1 .

  ?p1 aas-refb:idShort "ratedPower" ;
      aas-prop:value ?v1 .

  FILTER (xsd:double(?v1) > 15.0)
}
\end{lstlisting}

\subsection{Q3: Aggregated Analytics over Production Lines}
\label{app:q3}

\begin{lstlisting}[language=SPARQL, basicstyle=\fontsize{6.4pt}{5.9pt}\ttfamily,caption={[Q3 — New representation]Q3 — New representation\\ \small Q3 performs a cross-AAS aggregation: for each AAS, it follows relationship elements in its submodels to other AASs and aggregates property values found in their submodel hierarchies.},label={lst:app-q3-new}]
PREFIX aas: <https://admin-shell.io/aas/3/>
PREFIX aas-ext: <https://admin-shell.io/aas/3/extended/>
PREFIX xsd: <http://www.w3.org/2001/XMLSchema#>

SELECT ?lineAAS (COUNT(DISTINCT ?compAAS) AS ?numDrives)
       (AVG(xsd:double(?val)) AS ?avgPower)
WHERE {
  ?lineAAS a aas:AssetAdministrationShell ;
           aas:submodel / aas-ext:resource / aas:submodelElement ?rel .
  ?rel a aas:RelationshipElement ;
       aas:second / aas-ext:resource ?compAAS .
  ?compAAS aas:submodel / aas-ext:resource / aas:submodelElement / (aas:value)* ?prop .
  ?prop aas:idShort "ratedPower" ;
        aas:value ?val .
}
GROUP BY ?lineAAS
\end{lstlisting}

\begin{lstlisting}[language=SPARQL, basicstyle=\fontsize{6.4pt}{5.9pt}\ttfamily,caption={[Q3 — Old representation]Q3 — Old representation \\ \small Q3 for the old representation performs the same aggregation, but references between AASs and to submodels exist only as identifier strings that must be resolved through value matching at every hop. Cross-AAS navigation therefore becomes a chain of identifier lookups instead of a continuous graph traversal.},label={lst:app-q3-old}]
PREFIX aas:     <https://admin-shell.io/aas/3/0/>
PREFIX aas-aas: <https://admin-shell.io/aas/3/0/AssetAdministrationShell/>
PREFIX aas-ref: <https://admin-shell.io/aas/3/0/Reference/>
PREFIX aas-key: <https://admin-shell.io/aas/3/0/Key/>
PREFIX aas-id:  <https://admin-shell.io/aas/3/0/Identifiable/>
PREFIX aas-sm:  <https://admin-shell.io/aas/3/0/Submodel/>
PREFIX aas-smc: <https://admin-shell.io/aas/3/0/SubmodelElementCollection/>
PREFIX aas-rel: <https://admin-shell.io/aas/3/0/RelationshipElement/>
PREFIX aas-prop:<https://admin-shell.io/aas/3/0/Property/>
PREFIX aas-refb:<https://admin-shell.io/aas/3/0/Referable/>
PREFIX xsd:     <http://www.w3.org/2001/XMLSchema#>

SELECT ?lineAAS (COUNT(DISTINCT ?compAAS) AS ?numDrives)
       (AVG(xsd:double(?val)) AS ?avgPower)
WHERE {
  ?lineAAS a aas:AssetAdministrationShell ;
           aas-aas:submodels / aas-ref:keys / aas-key:value ?smId .

  ?sm a aas:Submodel ;
      aas-id:id ?smId ;
      aas-sm:submodelElements ?rel .

  ?rel a aas:RelationshipElement ;
       aas-rel:second / aas-ref:keys / aas-key:value ?compId .

  ?compAAS a aas:AssetAdministrationShell ;
           aas-id:id ?compId ;
           aas-aas:submodels / aas-ref:keys / aas-key:value ?compSmId .

  ?compSm a aas:Submodel ;
          aas-id:id ?compSmId .

  ?compSm (aas-sm:submodelElements | aas-smc:value)+ ?prop .

  ?prop aas-refb:idShort "ratedPower" ;
        aas-prop:value ?val .
}
GROUP BY ?lineAAS
\end{lstlisting}

\end{document}